\documentclass{ws-ijmpd}
\usepackage[super]{cite}
\usepackage{xcolor}
\usepackage[verbose,hypertexnames=false]{hyperref}
\hypersetup{colorlinks=false,allbordercolors=blue,pdfborderstyle={/S/U/W 1}}
\usepackage{xcolor}
\definecolor{DarkGreen}{RGB}{0, 100, 0}

\def\beq{\begin{equation}}
\def\eeq{\end{equation}}

\newcommand{\bear}{\begin{eqnarray}} 
\newcommand{\ear}{\end{eqnarray}}

\begin{document}

%\markboth{V. Ivashchuk \& E. Trubach}
%{Photon sphere and eikonal QNMs for non-extremal  dyonic $A_2$-Toda black hole }

%%%%%%%%%%%%%%%%%%%%% Publisher's Area please ignore %%%%%%%%%%%%%%%
%\catchline{}{}{}{}{}
%%%%%%%%%%%%%%%%%%%%%%%%%%%%%%%%%%%%%%%%%%%%%%%%%%%%%%%%%%%%%%%%%%%%

\title{Photon sphere and eikonal quasinormal modes \\ for non-extremal  dyonic $A_2$ Toda black hole }

\author{V. D. Ivashchuk}

\address{ Scientific Research Center of Applied Metrology ``Rostest'',
          \\46 Ozyornaya St., Moscow 119361,  Russian Federation \\
          ivashchuk@mail.ru }

\address{Institute of Gravitation and Cosmology, 
 \\ Peoples' Friendship University of Russia (RUDN University),
 \\ 6 Miklukho-Maklaya St., Moscow 117198, Russian Federation
  }

\author{E. E. Trubach}

\address{Chair of Theoretical  Nuclear Physics,  LaPlaz Institute,
 \\ National Research Nuclear University MEPhi,
 \\ 31 Kashirskoe sh.,  Moscow, 115409, Russian Federation}

\maketitle

%\begin{history}
%\received{(Day December 2026)}
%\revised{(Day Month Year)}
%\accepted{(Day Month Year)}
%\published{(Day Month Year)}
%\end{history}

\begin{abstract}

 We consider a non-extremal dilatonic dyonic black hole carrying electric and magnetic charges,
$Q_1$ and $Q_2$, within a four-dimensional gravitational model containing one scalar field and one
Abelian two-form. The dilaton coupling constant satisfies $\lambda^2 = \frac{3}{2}$, and the solution is associated
with the $A_2$ Toda chain. Circular null geodesics are described by a fifth-degree polynomial
master equation for the photon-sphere radial coordinate $R_0$. Previous studies established the
existence and uniqueness of its solution outside the event horizon, $R_0 > 2 \mu$, and the instability
of the corresponding photon orbits. Here we derive expressions for the orbital angular
frequency, the Lyapunov exponent, and the eikonal quasinormal mode frequencies of a neutral
massless test scalar field. All these quantities are expressed in terms of the unique root
$x_0 = R_0/(2\mu)$ of the master equation satisfying $x_0 > 1$. The Schwarzschild and 
Reissner-Nordstr\"om limits are recovered, and numerical examples are presented.

\end{abstract}


\ccode{PACS number: 04.70.Bw.}

\color{black}
 \section{Introduction}
 
 Black-hole physics has become an observationally driven subject. The evidence
 for a compact object at the Galactic Centre,\cite{Ghez} together with the
 direct detection of gravitational waves from merging black holes,\cite{Abbott}
 has made detailed comparisons between general relativity and its modifications
 a central problem. Many such extensions contain additional scalar fields and
 antisymmetric gauge fields, and therefore naturally admit dilatonic black-hole
 solutions.
 
  The present paper continues the study of one configuration of this
 type: a non-extremal dyonic black hole supported by one scalar field and one
 Abelian two-form, with the dilatonic coupling fixed by $\lambda^2=3/2$. This
 value is singled out by Kaluza--Klein reduction from five dimensions,\cite{Lee}
  and the corresponding moduli functions are generated by the $A_2$
 Toda chain.\cite{ABDI} The solution carries both electric and magnetic
 charges, $Q_1$ and $Q_2$, and is a composite dyon; the non-composite
 ``dyon-like'' case was discussed in Ref.~\refcite{ABI}. This work  extends
 Ref.~\refcite{IT_IJGTP}, where the photon sphere of this black hole and its shadow were
 analyzed. Earlier studies of dilatonic dyonic and dyon-like solutions include
 Refs.~\refcite{ABDI,ABI,MBI}; for a broader review of spherically symmetric black holes
 and branes in models with scalar fields and antisymmetric forms, see Refs.
 ~\refcite{BronShikin}--\refcite{Ifbb} and references therein.
 
 Dyon-like solutions with two Abelian two-form fields have been considered for
 various Lie algebras and dilatonic couplings $\lambda_1,\lambda_2$
 \cite{GM,KLOPP,ABI,Dav,GalZad,AIMT}. A particularly important case is
 $A_1+A_1$, where $\lambda_1\lambda_2=1/2$;\cite{GM,KLOPP,ABI,AIMT,IMNT} for equal couplings,
 $\lambda_1=\lambda_2=\lambda$, this gives $\lambda=\pm\sqrt{1/2}$, a value
 that appears in certain four-dimensional supergravity and string-inspired
 models. \cite{GM,KLOPP,CGP}  Composite dyonic solutions have also been studied
 extensively;\cite{ChHsuL,GKLTT,PTW,Br0,ABDI,IKMN} in particular, the solution
 of Ref.~\refcite{ChHsuL} (see also Ref.~\refcite{Br0}) is a non-composite version of the
 configurations described in Refs.~\refcite{GM,KLOPP}. The $A_2$ Toda solution used here
 belongs to this family but has quadratic moduli functions
 $H_s=1+P_s/R+P_s^{(2)}/R^2$, which makes the analysis of circular null
 geodesics more involved than in the $A_1+A_1$ case.
 
 The photon sphere plays a special role in black-hole phenomenology. In the
 eikonal limit, the real part of the quasinormal mode (QNM) frequency is controlled by
 the orbital frequency of the unstable circular null geodesic, while the
 imaginary part is controlled by the corresponding Lyapunov exponent.\cite{CMBWZ,KZh}
  The same geodesic determines the critical impact parameter and hence the
 theoretical shadow radius, which is relevant to the interpretation of the Event Horizon Telescope
 observations of $M87^*$ and $Sgr \ A^*$.\cite{Vagn,PTs}
 
  Photon spheres also govern the
 high-frequency absorption cross section and, for a radiation fluid, coincide
 with Bondi's sonic horizon. \cite{CGP} These applications have motivated a
 systematic study of circular null geodesics in modified-gravity and
 supergravity backgrounds.
 
 For the metric considered here, circular null geodesics with fixed radius
 $R=R_0$, i.e.\ photon-sphere orbits, were studied in Ref.~\refcite{IT_IJGTP}.
 Uniqueness of the photon sphere outside the horizon was established in 
 Refs.~\refcite{IT_IJGTP} and~\refcite{CGP}, and the explicit fifth-degree polynomial master equation
  for $R_0$  was derived in Ref.~\refcite{IT_IJGTP}. The associated characteristics of the photon
 sphere are important for the eikonal QNM spectrum, the shadow radius, and
 circular orbits of massive test particles (see Refs.~\refcite{Vagn,KZh,CGP,BTIMNU,PTs}
  and references therein). Recently, the
 analogous problem for the coupling $\lambda^2=1/2$, with moduli functions
 $H_s=1+P_s/R$ and a cubic master equation, was analyzed for the non-extremal
 $A_1+A_1$ Toda dyonic black hole. \cite{IKMN}
 
 The paper is organized as follows. Section~2 introduces the gravitational model
 and the explicit dyonic black-hole solution. Section~3 contains the dynamical
 analysis: the master equation for the null circular orbit radius $R_0$, the
 uniqueness of the photon sphere for $R_0>2\mu$, and the instability of the
 circular null geodesics. Section~4 discusses applications of the photon sphere,
 including the orbital angular frequency, the Lyapunov exponent, and the eikonal QNM
 frequencies. Black-hole shadows for this solution were considered earlier in Ref.~\refcite{IT_IJGTP}.
 
%%%%%%%%%%%%%%%%%%%%%%%%%%%%%%%%%%%%%%%%%%%%%%%%%%%%%%%%%%%%%%%%
\section{Black hole dyonic solution}
%%%%%%%%%%%%%%%%%%%%%%%%%%%%%%%%%%%%%%%%%%%%%%%%%%%%%%%%%%%%%%%%
We consider a model governed by the action
\begin{eqnarray}
 S= \frac{1}{16 \pi G}  \int d^4 x \sqrt{|g|}\biggl\{ R[g] -
   g^{\mu \nu} \partial_{\mu} \varphi  \partial_{\nu} \varphi
   - \frac{1}{2} e^{2 \lambda \varphi} F_{\mu \nu} F^{\mu \nu }
 \biggr\},   \label{i.1} 
\end{eqnarray}
where $g= g_{\mu \nu}(x)dx^{\mu} \otimes dx^{\nu}$ is the metric,
 $\varphi $ is the  scalar field, 
 $F = dA  =  \frac{1}{2} F_{\mu \nu} dx^{\mu} \wedge dx^{\nu}$
is the $2$-form with $A = A_{\mu} dx^{\mu}$; 
$G$ is the gravitational constant;
 $\lambda$ is  the coupling constant  
 and  $|g| =   |\det (g_{\mu \nu})|$.
 
  Here  we consider the case
 \beq \label{ii.2}
 \lambda^2 = \frac{3}{2}
 \eeq
 which corresponds to Kaluza-Klein reduction from $5D$ gravitational model \cite{Lee} . 
   
We consider the dyonic black hole solution \cite{ABDI} to the field equations 
corresponding to the action (\ref{i.1}), which is defined on the manifold
\begin{equation} \label{i.2}
{\cal M }  =    (2\mu, + \infty)  \times S^2 \times  R,
\end{equation}
and has the following form
\bear  
 ds^2 = (H_1 H_2 )^{1/2}
 \biggl\{ -  H_1^{-1 } H_2^{-1} 
 \left( 1 - \frac{2\mu}{R} \right)  dt^2  
  +  \frac{dR^2}{1 - \frac{2\mu}{R}} + R^2  d \Omega^2_{2}
  \biggr\},  \label{i.3}  \\  
 \exp(\varphi)=  H_1^{\lambda/2 } H_2^{- \lambda/2}, \label{i.3a}
 \\  \label{i.3bem}
 F=  \frac{Q_1}{R^2}   H_{1}^{-2} H_2  dt \wedge dR
     +  Q_2 \tau.
\ear
Here  $Q_1$ is the electric charge and $Q_2$ is the magnetic charge, 
$\mu > 0$,  $d \Omega^2_{2} = d \theta^2 + \sin^2 \theta d \phi^2$
is the  metric on the unit sphere $S^2$
 ($0< \theta < \pi$, $0< \phi < 2 \pi$) and
 $\tau = \sin \theta d \theta \wedge d \phi$
is the  volume form on $S^2$. 
We set the speed of light to unity. 

The functions $H_s$ are as follows 
\beq \label{i4.5}
H_s = 1 + \frac{P_s}{R} + \frac{P_s^{(2)}}{R^2},
\eeq
where
\bear \label{i4.6}
 2 Q_s^2 = \frac{P_s (P_s + 2 \mu) (P_s + 4 \mu)}{P_1 + P_2 + 4 \mu},
 \\ \label{i4.6a}
 P_s^{(2)} = \frac{P_1 P_{2} (P_s + 2 \mu) }{2 (P_1 + P_2 + 4 \mu)},
\ear
$s = 1,2$.

The (moduli) functions $H_s$ arise from a Toda chain 
associated with the Lie algebra $A_2$.\cite{ABDI}. 
(For an early spherically symmetric dyonic solution governed by the $A_2$ Toda chain, see Ref.~\refcite{Lee}.)

They satisfy the following boundary conditions:
\beq \label{i3.1a}
  H_s  \to H_{s0} = 1 + \frac{P_s}{2 \mu} + \frac{P_s^{(2)}}{(2 \mu)^2}  > 0
\eeq
as $R \to 2\mu $, and
\beq \label{i3.1b}
  H_s    \to 1
\eeq
as $R \to +\infty$, $s = 1,2$.

The solution is well defined for $R > 2\mu$. It is a composite 
brane solution describing a configuration of two intersecting non-extremal black 
$0$-branes (one electric and one magnetic), in the case where the intersection rule
corresponds to the Lie algebra $A_2 = sl(3)$.\cite{IMtop}

The first boundary condition (\ref{i3.1a}) supports a horizon at 
$R =  2 \mu$ while the second one (\ref{i3.1b}) implies 
the asymptotic flatness of the metric as 
$R \to +\infty$.

  In a special case when   $P_1 = P_2 = P$ the  metric (\ref{i.3}) 
 coincides with the  Reissner-Nordstr\"om metric and $\varphi = 0$. 
By using new radial variable $r = R +  \frac{P}{2}$ we obtain
  \beq  
   ds^2 = - A(r)   dt^2    +  \frac{dr^2}{A(r)} + r^2  d \Omega^2_{2},
      \label{i.RN_true}
    \eeq  
  where
     \bear \label{i.RN_A}
     A(r) = 1 - \frac{2GM}{r} +  \frac{Q^2_{RN}}{r^2},  \\
   2GM = P + 2\mu, \qquad Q^2_{RN} = \frac{1}{4} P (P+ 4 \mu) =  Q^2_{1}= Q^2_{2}.
   \label{i.RN_M_Q}
   \ear
   
Let us present few physical parameters associated with the black hole solution \cite{ABDI}.
The ADM gravitational mass $M$ reads (see (\ref{i.3})) as
  \beq \label{i5.1}
 GM =   \mu +  \frac{1}{4} (P_1 + P_2),
\eeq
where $G$ is the gravitational constant.
 
For the scalar charge we get from (\ref{i.3a})
\beq \label{i5.1s}
 Q_{\varphi} =  \frac{1}{2} \lambda (P_1 -   P_2).
\eeq
 The relations (\ref{ii.2}), (\ref{i5.1}), and (\ref{i5.1s}), 
imply the following identity \cite{ABDI}
 
 \beq \label{i5.1id}
     2 (GM)^2   +     Q_{\varphi}^2   = Q_1^2 + Q_2^2 + 2 \mu^2.
 \eeq
(For  $\mu = 0$ see  Ref.~\refcite{PTW}.)

\section{Circular geodesic solutions}

In this section we study the geodesic equations corresponding to the metric (\ref{i.3}),
 restricting our attention to circular solutions.

\subsection{Geodesic equations}

The geodesic equations may be written as the Euler-Lagrange equations
\beq \label{4.ELeqs}
    \frac{d}{d\tau}\left(\frac{\partial \mathcal{L}}{\partial \dot{x}^{\mu}}\right)
     - \frac{\partial \mathcal{L}}{\partial x^{\mu}} = 0,
\eeq
 corresponding to the Lagrangian
\beq \label{4.Lag}
    \mathcal{L} = \frac{1}{2}  g_{\mu \nu}(x) \dot{x}^{\mu}\dot{x}^{\nu}.
\eeq

Here $\dot{x}^{\mu}=dx^{\mu}/d\tau=u^{\mu}$ denotes the tangent vector, with 
 $x^{\mu}=x^{\mu}(\tau)$ and $\mu, \nu = 0,1,2,3$. The parameter $\tau$ is the proper 
 time for a massive point particle moving along a timelike geodesic, and it serves as the 
 affine parameter in the null case. In what follows we adopt the normalization
 \beq \label{4.normal}
      g_{\mu \nu}(x) u^{\mu} u^{\nu} = -k,
 \eeq
 where $k= 0,1$ corresponds to  null and timelike geodesics, respectively. 
The quantity $(-k/2)$ is just the conserved energy integral obtained from the Lagrange equations 
(\ref{4.ELeqs}). 

In what follows we use the relations for  the redshift function $A(R)$ and angular metric function $C(R)$: 
\bear
A =A(R) = (H_1 H_2)^{-1/2} \left(1-\frac{2\mu}{R}\right),
    \label{4.A} \\   
C =C(R) = (H_1 H_2)^{1/2} R^2.      \label{4.C}
\ear

Here, we confine our investigation to timelike and null geodesics 
lying strictly within the equatorial plane $\theta = \pi/2$. 
Exploiting this symmetry simplifies the dynamics to an effective three-dimensional system, 
whose Lagrangian $\mathcal{L}_{*}$ obtained directly from the metric in Eq.~(\ref{i.3}) takes the form
\beq \label{4.Lagrangian}
     2 \mathcal{L}_{*}
    = - A(R) \dot{t}^2 + (A(R))^{-1} \dot{R}^2 + C(R) \dot{\phi}^2.
\eeq

%The Lagrangian $\mathcal{L}_{*}$
%describes the solutions to  geodesic equations which correspond to the variables  $t$, $R$,  $\phi$ 
%and $\theta = \pi/2$. 
The geodesic equation  for the  variable $\theta$ is obeyed identically 
due to our choice of $\theta = \pi/2$.

For the cyclic coordinates $t$ and $\phi$ we find the following integrals of motion:
\beq \label{4.ELhat}
  \hat{E} = A(R) \dot{t},\qquad  \hat{L} = C(R) \dot{\phi}.
\eeq
For $k=1$, they describe the total energy $E = \hat{E} m$ 
and angular momentum $L = \hat{L} m$ of a test (neutral point-like) particle with mass $m > 0$.

Eq. (\ref{4.normal}) for the metric  (\ref{i.3}) reads
\beq \label{eq:k}
    -  A(R) \dot{t}^2 + 
       (A(R))^{-1} \dot{R}^2 + C(R) \dot{\phi}^2 = -k. 
\eeq
By using (\ref{4.ELhat}) 
and (\ref{eq:k}), 
we are led to relation  
\beq \label{4.EqForR}
    \dot{R}^2 + U(R) = \hat{E}^2,
\eeq
where
\bear \nonumber
    U = U(R) = A(R) \left( k +  \frac{\hat{L}^2}{ C(R) }   \right) \qquad  \\ 
    = (H_1 H_2)^{-1} \left(1-\frac{2\mu}{R}\right)
    \left( k (H_1 H_2)^{1/2}  + \frac{\hat{L}^2}{ R^2}\right) \label{4.eff_pot}
\ear
is the effective potential.

The Lagrange equation for the radial coordinate $R$ reads
\beq \label{4.EqForRtrue}
   2 \ddot{R} +  \frac{d U}{d R} = 0.
\eeq
 
\subsection{Circular photon orbits}

Now we study null geodesics. For the effective potential (\ref{4.eff_pot}) we obtain
\begin{equation} \label{4.eff_pot_x}
    U =  \frac{\hat{L}^2}{(2 \mu)^2 } \frac{(x -1)}{ H_1 H_2 x^3},
\end{equation}
where
\begin{equation} 
  \label{4.xp}
  x = R/(2 \mu), \qquad p_s = P_s/(2 \mu),
\end{equation}
are  dimensionless parameters, $s = 1,2$. 
Here 
 \color{black}
\beq \label{i4.5x}
H_s = H_s(x) = 1 + \frac{p_s}{x} + \frac{q_s}{x^2},
\eeq
where
 \begin{equation} 
  q_s = p_s^{(2)} = \frac{p_1 p_2 (p_s + 1)}{2 (p_1 + p_2 + 2)},
\label{i4.qs}
\end{equation}
$s = 1,2$.
   
Let us consider circular solutions for the null geodesic equations obeying
\beq \label{4.R0}
  R (\tau) = R_0 = {\rm const}, \qquad R_0 > 2 \mu.
 \eeq 
 Here $R_0$ is the radial coordinate of the photon sphere (``radius''). 

  In this case $\hat{L} \neq 0$ and the radial equation (\ref{4.EqForRtrue}) for 
 $R = R_0$  with $k= 0$ reads 
  \begin{equation}           
   \frac{dU}{dR} = 0, 
    \label{4.masteqR_0}
  \end{equation} 
where
\begin{equation}           
      \frac{dU}{dR} =  - \frac{\hat{L}^2 F(x)}{4 (2 \mu)^3 (p_1 + p_2 + 2)^2 x^8(H_1 H_2)^2}.  
       \label{4.dUdR}
\end{equation} 
and
  \begin{eqnarray}   
     F(x) = 8(p_1 + p_2 + 2)^2 x^5  
   +   4(p_1 + p_2 - 3)(p_1 + p_2 + 2)^2 x^4 \nonumber \\ 
       - 8(p_1 + p_2)(p_1 + p_2 + 2)^2 x^3   
     -4p_1 p_2(p_1+p_2+ 2)(p_1 p_2+2 p_1+2 p_2+3)x^2  \nonumber \\ 
        - 2p_1^2 p_2^2(p_1 + 1)(p_2 + 1)x  
    +  p_1^2 p_2^2(p_1 + 1)(p_2 + 1). \qquad \qquad
        \label{4.F}
 \end{eqnarray}  

The relation  (\ref{4.masteqR_0}) is equivalent
to  fifth order polynomial  master equation
\begin{equation}
F(x) = 0.
\label{4.masteqx}
\end{equation}

\color{black}
 {\bf Proposition 1. \cite{IT_IJGTP}} {\it For all $\mu > 0$, $P_1 > 0$ and  $P_2 > 0$ 
the  equation  (\ref{4.masteqR_0}) 
has one and only one real solution $R_0$ which satisfies the inequality $R_0 > 2 \mu$}.

 Proposition 1 establishes that a unique photon sphere exists outside the event horizon 
 of the metric (\ref{i.3}) for any valid choice of parameters. 
 This result follows directly from the proposition below.
 
 {\bf Proposition 2. \cite{IT_IJGTP}} {\it For all  $p_1 > 0$,  $p_2 > 0$ 
the fifth order polynomial (reduced master) equation  (\ref{4.masteqx})
has one and only one real solution $x = x_{0}$ which satisfies the inequality $x_{0} > 1$.} 
 
It follows from   (\ref{4.dUdR})  and $R = 2 \mu x$ that \cite{IT_IJGTP}
\begin{equation}           
      \left(\frac{d^2 U}{d R^2}\right)_{R = R_0} =   
   - \frac{ \hat{L}^2 \left(\frac{d F}{dx}\right)_{x = x_0}}{4(2 \mu)^4(p_1 + p_2 + 2)^2 x_0^8(H_1(x_0) H_2(x_0))^2},  
       \label{4.d2UdR2}
\end{equation} 
where $F(x)$ is given by (\ref{4.F}) and $x_0$ is the unique root of 
fifth order polynomial $F(x)$, i.e. $F(x_0) = 0$, which obeys $x_0 >1$.  

The circular null geodesics are unstable by the following proposition.
 
 {\bf Proposition 3. \cite{IT_IJGTP}} {\it For all $\mu > 0$, $P_1 > 0$,  $P_2 > 0$  
 the circular photonic geodesics given by unique solution  to master equation  
 (\ref{4.masteqx}) (or, equivalently $\left(\frac{d U}{d R}\right)_{R = R_0} = 0$)
  with $ R_0 = 2 \mu x_{0} > 2 \mu$  
 are unstable due to inequality 
 \begin{equation}
 \left(\frac{d^2 U}{d R^2}\right)_{R = R_0} < 0.
 \label{4.d2UdR2neg}
 \end{equation}
}

 \section{Applications}
   Here we outline certain applications of the photon sphere.
   
   \subsection{Orbital angular frequency and Lyapunov exponent}
     
 Let us use the standard procedure from Refs.~\refcite{PTs,IBBKMNZ}.
 We define reduced effective potential as 
  \bear \nonumber
    \hat{U}(R) = U/\hat{L}^2 =  \frac{A(R)}{ C(R) }   \qquad  \\ 
        = (H_1 H_2)^{-1} \left(1-\frac{2\mu}{R}\right) \frac{1}{ R^2},
    \label{4.eff_pot_2}
   \ear  
  where $\hat{L} \neq 0$.

    From Eqs. (\ref{4.ELhat}) it follows that
    \begin{equation} \label{b.67}
         A(R_0) \dot t = \hat{E} \Rightarrow t - t_0 = \frac{\hat{E}}{A(R_0)}(\tau - \tau_0),
    \end{equation}
    \begin{equation} \label{b.68}
     C(R_0)\dot\phi = \hat{L} \Rightarrow \phi - \phi_0 = \frac{\hat{L}}{C(R_0)}(\tau - \tau_0),
     \end{equation}
      where $t_0,\tau_0,\phi_0$ are arbitrary constants. Thus,
      \begin{equation}\label{b.69}
        \phi - \phi_0 = \Omega_c (t - t_0),
      \end{equation}
       where
      \begin{equation}\label{b.70}
       \Omega_c = \frac{\hat{L} A(R_0)}{\hat{E} C(R_0)} = \hat{L} \hat{U}(R_0)/\hat{E}
      \end{equation}
      is the angular orbital frequency. Here and in what follows, we set for speed of light $c = 1$.
                 
     From Eq. (\ref{4.EqForR}) we obtain:
       \begin{equation}\label{b.71}
            U(R_0) = \hat{E}^2 \Rightarrow \hat{E} =
            \pm \sqrt{U(R_0)} = \pm |\hat{L}|\sqrt{\hat{U}(R_0)},
       \end{equation}
        and hence
       \begin{equation}
         \label{b.72}
         \Omega_c = \pm \frac{\hat{L}}{|\hat{L}|}\sqrt{\hat{U}(R_0)}.
        \end{equation}

       For the absolute value of the orbital angular frequency (\ref{b.72}) we get  
        \begin{equation}
        \label{b.72mod}
         |\Omega_c| =  \sqrt{\hat{U}(R_0)}
          =  R_0^{-1} ( H_1 H_2)^{-1/2} \left(1-\frac{2\mu}{R_0}\right)^{1/2},
        \end{equation}
      or, (see (\ref{4.xp})) 
       \begin{equation}
         \label{b.72con}
       |\Omega_c| =  \frac{\left(1-\frac{1}{x_0}\right)^{1/2}}{2 \mu x_0 ( H_1 (x_0)H_2(x_0))^{1/2}}.
       \end{equation}              
              
      Let us fix $\mu > 0$. We get 
       \begin{equation}
       \label{b.118}
        |\Omega_{c}| \to \frac{1}{3 \mu \sqrt{3}}  
       \end{equation}
      in the (Schwarzschild) limit when $p_1 \to +0$, $p_2 \to +0$.      
             
        Now, let us put $P_1 = P_2 = P$. We obtain $R_0 = 2 \mu x_0$,                   
         $H_1 = H_2 = \left(1 + \frac{P}{2R_0} \right)^2$ and hence 
         \begin{equation}
            \label{b0_sym}
            |\Omega_c| = (2 \mu x_0)^{-1} 
            \left(1 + \frac{p}{2x_0} \right)^{-2} \left(1-\frac{1}{x_0}\right)^{1/2}, 
         \end{equation}
     where $p = P/(2 \mu)$ and $x_0 =   \frac{1}{4} \left( p + 3  \right)  + \frac{1}{4}\sqrt{ p^2 + 2 p  + 9}$. 
     Relation (\ref{b0_sym}) is in agreement with the well-known formula for critical impact parameter $b_c$
     of the  non-extremal  Reissner-Nordstr\"om  charged black hole:\cite{Vert}
        \begin{equation}
            \label{b0_RN}
          b_c^{-1} = |\Omega_c| = \frac{\sqrt{A(r_0)}}{r_0}, 
        \end{equation}
     where $r_0 = R_0 +  \frac{P}{2} = R_0 ( H_1(R_0) H_2(R_0))^{1/4}$ and $A(r_0) =  1 - \frac{2GM}{r_0} +  \frac{Q^2_{RN}}{r_0^2}$. 
          
     Relation (\ref{4.d2UdR2}) may be used  for the calculation of the Lyapunov constant
        \begin{equation}           
          \lambda_L = \frac{1}{2} A(R_0) \frac{\sqrt{- 2 \left(\frac{d^2 \hat{U}}{d R^2}\right)_{R = R_0}}}{\sqrt{\hat{U}(R_0)}}. 
             \label{4.Lyap}
        \end{equation}
                  
      By using (\ref{4.A}), (\ref{4.C}) and (\ref{4.eff_pot_2}) we 
     obtain 
     \begin{equation}           
      \lambda_L =  R_0 
           \sqrt{- \frac{1}{2}  \left(1-\frac{2\mu}{R_0}\right) \left(\frac{d^2 \hat{U}}{d R^2}\right)_{R = R_0}}. 
       \label{4.Lyap_1}
    \end{equation}

    Using the dimensionless parameters (\ref{4.xp}) and (\ref{4.d2UdR2}) we get
     \begin{equation}
        \label{Lyap_dim}
    \lambda_L  = 
    \frac{\sqrt{\left(1-\frac{1}{x_0}\right) 
    \left(\frac{d F}{dx}\right)_{x = x_0}}}{4 \mu \sqrt{2}  (p_1 + p_2 + 2) x_0^3 H_1(x_0) H_2(x_0)}.
     \end{equation}

      \subsection{Eikonal quasinormal modes }
          
         Here we outline the eikonal spectrum for a neutral massless scalar test field ($\Psi$)
         defined  on the background described by the metric (\ref{i.3}) with parameters $P_1 > 0$  and $P_2 > 0$. 
          
        The radius of  photon sphere  and the effective
        potential (\ref{4.eff_pot}) $U(R) = \hat{U}(R) \hat{L}^2$
        ($k =0$) with ``quantized''  $\hat{L}^2$,  i.e. replaced by $ l (l+1)$,
      \begin{equation} 
       \label{5.1}
       V_{eik} (R) = \frac{A(R)l (l+1)}{C(R)}, 
      \end{equation}
     \begin{figure}[b]
     \centerline{\includegraphics[width=6.1cm]{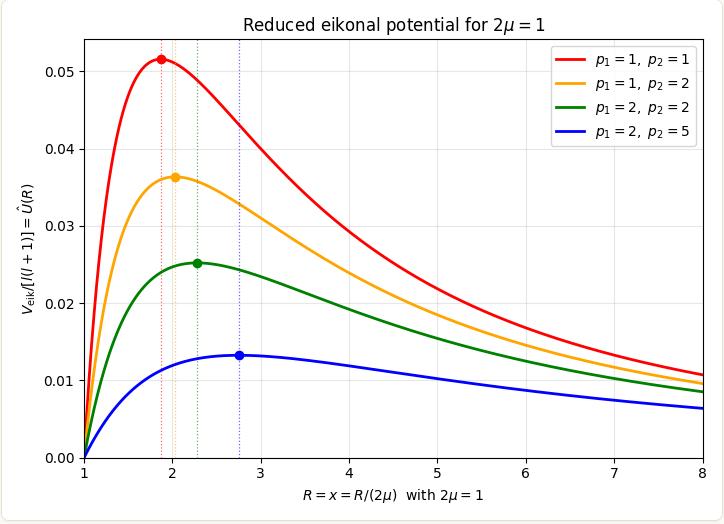}}
     \vspace*{8pt}
     \caption{Reduced effective (eikonal) potential $\hat{U}(R) = A(R)/C(R)$ for four
     pairs of dimensionless parameters $(p_1, p_2)$ with $2 \mu = 1$. The dots indicate the maxima
     corresponding to unstable circular null geodesics.}
     \label{V}
     \alttext{Description of the figure}
     \end{figure}
     where $l = 0, 1, 2, \dots $,
     may be used to calculate  the ``spectrum'' of  quasinormal modes (QNMs) for 
     certain test fields in the eikonal approximation \cite{KSt}, i.e. when $l \to + \infty$.
     The functions $A(R)$ and $C(R)$ are defined by  formulas (\ref{4.A}), (\ref{4.C}), respectively.
          
     The scalar field satisfies standard massless Klein-Gordon equation
          \begin{equation}
          \label{5.QNM2}
          \Delta \Psi =\frac{1}{\sqrt{\vert g \vert }}\partial_{\mu}
           (\sqrt{\vert g\vert }g^{\mu \nu } \partial_{\nu } \Psi )=0.
          \end{equation}
          
       We are seeking the solution to equation (\ref{5.QNM2}) by using a  separation of variables 
         \begin{equation}
          \label{5.QNM3}
          \Psi = e^{-i \omega t} \Psi_{1}(R) Y_{lm}.
         \end{equation}
          Here $Y_{lm}$ are  spherical harmonics. 
          
            Introducing the tortoise
            coordinate $R_*$, defined by $dR_{*}/dR = 1/A(R)$, and writing 
            $\Psi_{1}(R) = \Psi_{*}(R)/\sqrt{C(R)}$, we impose the
            standard quasinormal-mode boundary conditions for $\Psi_{*}(R)$: \cite{KZh} 
            purely ingoing waves at the event horizon ($R \to 2 \mu $)
            and purely outgoing waves at spatial infinity ($R \to + \infty$).
          %$\Psi_{1}(R)$ obeys   
          %QNM boundary conditions with $|\Psi_{1}(R)| \to + \infty$ in two limits:
          %as $R \to 2 \mu $ and $R \to + \infty$.
          
          By choosing an appropriate
          sign for  $\omega$ we get  the  
          asymptotic expressions for the real and imaginary parts 
          of complex  $\omega$ in the
          eikonal approximation (as $l \to + \infty$), see Ref.~\refcite{CMBWZ}:
           \begin{eqnarray}
            {\rm Re}(\omega)  &=&   \left(l + \frac{1}{2}\right) |\Omega_c| + O(1/l),  \label{b4.11Re}
                \\
           {\rm Im}(\omega)  &=&  - \left(n + \frac{1}{2}\right)  \lambda_L + O(1/l), 
            \label{b4.11Im}
          \end{eqnarray}
           where $|\Omega_c|$ is the the absolute value of the orbital angular frequency  
           given by (\ref{b.72con}), and $\lambda_L$ is Lyapunov constant given by (\ref{Lyap_dim})
              and $n = 0, 1, 2, \dots $ is fixed  overtone number.        
          
          We consider two limits: $P_1=P_2=0$ (Schwarzschild) and $P_1=P_2=P>0$ (Reissner-Nordstr\"om). 
          In the first, the eikonal QNM relations (\ref{b4.11Re},\ref{b4.11Im}) yield 
          \begin{eqnarray}\nonumber
           {\rm Re}(\omega)&=&\left(l+\frac{1}{2}\right)\sqrt{\frac{GM}{r_0^3}}+O(1/l),\\ \nonumber
          {\rm Im}(\omega)&=&-\left(n+\frac{1}{2}\right)\sqrt{\frac{GM}{r_0^3}}+O(1/l),
          \end{eqnarray} 
          with $r_0=3GM$ (photon sphere), matching Ref. ~\cite{1984PhLA..100..231B}. In the second, they give 
          \begin{eqnarray} \nonumber
          {\rm Re}(\omega)&=&\left(l+\frac{1}{2}\right)\sqrt{\frac{GM}{r_0^3}-\frac{Q_{RN}^2}{ r_0^4}}+ O(1/l),\\
          {\rm Im}(\omega)&=&-\left(n+\frac{1}{2}\right)\sqrt{\frac{GM}{r_0^3}-\frac{Q_{RN}^2}{ r_0^4}} 
          \sqrt{\frac{3 GM}{r_0}-\frac{4 Q_{RN}^2}{r_0^2}} + O(1/l) \nonumber
          \end{eqnarray}
          with $r_0=\frac{3GM}{2}+\frac12\sqrt{9(GM)^2 - 8Q_{RN}^2}= R_0+ \frac{P}{2}$ (radius of photon orbit), 
          consistent with Ref. ~\cite{1996PhRvD..54.7470A} after identifying 
          % (\ref{i.RN_M_Q}) 
          $Q^2_{RN} = \frac{1}{4} P (P+ 4 \mu) =  Q^2_{1}= Q^2_{2}$. 
          
          Here we present a short table with values of $x_0$, 
          $|\Omega_c|$,  $\lambda_L$,  electric charge  $Q_1$, magnetic charge $Q_2$, 
          and  mass parameter $GM$ for  four pairs of  parameters $(p_1, p_2)$.         
                    
              \begin{table}[ht]
              \centering
              \small
              \setlength{\tabcolsep}{4pt}
              \tbl{Photon-sphere reduced radius $x_0=R_0/(2\mu)$, absolute value of the orbital angular 
              frequency $|\Omega_c|$, the Lyapunov exponent $\lambda_L$, electric charge
              $Q_1$, magnetic charge $Q_2$, and ADM mass parameter $GM$ for the
              non-extremal dyonic $A_2$-Toda black hole
              and four pairs of dimensionless parameters $(p_1 = P_1/(2 \mu), p_2 = P_2/(2 \mu))$.
              The radius $x_0>1$ is the unique root of the fifth-order master
              equation $F(x_0)=0$, Eq. (\ref{4.masteqx}); $|\Omega_c|$ and $\lambda_L$ are given
              by Eqs. (\ref{b.72con}) and (\ref{Lyap_dim}), respectively. The charges $Q_1$  and
              $Q_2$  are computed from Eq. (\ref{i4.6}), and $GM$ from Eq. (\ref{i5.1}). \label{tab}}
              {\begin{tabular}{cc|cccccc}
              \toprule
              $p_1$ & $p_2$
                    & $x_0$
                    & $|\Omega_c|\,(2\mu)$
                    & $\lambda_L\,(2\mu)$
                    & $|Q_1|/(2\mu)$
                    & $|Q_2|/(2\mu)$
                    & $GM/(2\mu)$ \\
              \colrule
              1 & 1 & 1.8660254038 & 0.2270833462 & 0.1942924377
                    & 0.8660254038 & 0.8660254038 & 1.00 \\
              1 & 2 & 2.0314551216 & 0.1906543764 & 0.1564825270
                    & 0.7745966692 & 1.5491933385 & 1.25 \\
              2 & 2 & 2.2807764064 & 0.1587905851 & 0.1258733136
                    & 1.4142135624 & 1.4142135624 & 1.50 \\
              2 & 5 & 2.7493007770 & 0.1151395537 & 0.0865843628
                    & 1.1547005384 & 3.4156502553 & 2.25 \\
              \botrule
             \end{tabular}}
              \end{table}

%%%%%%%%%%%%%%%%%%%n%%%%%%%%%%%%%%%%%%%%%%%%%%%%%%%%%%%%%%%%%%%%%
\section{Conclusions}
%%%%%%%%%%%%%%%%%%%%%%%%%%%%%%%%%%%%%%%%%%%%%%%%%%%%%%%%%%%%%%%%
     In this work, we have extended the study of the non-extremal dilatonic dyonic black hole
     associated with the $A_2$ Toda chain and characterized by the dilaton coupling constant $\lambda^2=3/2$.
     
     The quadratic structure of the moduli functions in the inverse radial coordinate leads to a
     fifth-degree polynomial master equation governing the location of the photon sphere. The
     existence and uniqueness of its solution outside the event horizon, as well as the instability of
     the corresponding circular null geodesics, were established in Ref.~\refcite{IT_IJGTP}.
     
     We have derived explicit expressions for the orbital angular frequency and the Lyapunov
     exponent in terms of the unique dimensionless root $x_0 > 1$ of the master equation. These
     quantities determine the real and imaginary parts of the quasinormal mode frequencies of a
     neutral massless test scalar field in the eikonal approximation.
     The resulting expressions recover the known Schwarzschild and Reissner-Nordstr\"om limits.
     Numerical examples illustrate the dependence of the photon-sphere location, orbital angular
     frequency, and Lyapunov exponent on the dimensionless parameters $p_1$  and $p_2$.

  \section*{Acknowledgments}
  We thank the organizers of the ICPPA-26 conference.


\begin{thebibliography}{99}
	
	\bibitem{Ghez}
	A. M. Ghez \emph{et al.},
	Astrophys. J. \textbf{509} (1998) 678.
	
	\bibitem{Abbott}
	B. P. Abbott \emph{et al.},
	Phys. Rev. Lett. \textbf{116} (2016) 061102.
	
	\bibitem{Lee}
	S.-C. Lee,
	Phys. Lett. B \textbf{149} (1984) 98.
	
	\bibitem{ABDI}
	M. E. Abishev \emph{et al.},
	Class. Quantum Grav. \textbf{32} (2015) 165010.
	
	\bibitem{ABI}
	M. E. Abishev, K. A. Boshkayev and V. D. Ivashchuk,
	Eur. Phys. J. C \textbf{77} (2017) 180.
	
	\bibitem{IT_IJGTP}
	V. D. Ivashchuk and E. E. Trubach,
	Int. J. Gravit. Theor. Phys. \textbf{2} (3) (2026) 1;
	doi: 10.53941/ijgtp.2026.100015
	
	\bibitem{MBI}
	A. N. Malybayev, K. A. Boshkayev and V. D. Ivashchuk,
	Eur. Phys. J. C \textbf{81} (2021) 475.
	
	\bibitem{BronShikin}
	K. A. Bronnikov and G. N. Shikin,
	Russ. Phys. J. \textbf{20} (1977) 1138.
	
	\bibitem{Gibbons}
	G. W. Gibbons,
	Nucl. Phys. B \textbf{207} (1982) 337.
	
	\bibitem{GibW}
	G. W. Gibbons and D. L. Wiltshire,
	Nucl. Phys. B \textbf{287} (1987) 717.
	
	\bibitem{Hein}
	O. Heinrich,
	Astron. Nachr. \textbf{309} (1988) 249.
	
	\bibitem{GM}
	G. W. Gibbons and K. Maeda,
	Nucl. Phys. B \textbf{298} (1988) 741.
	
	\bibitem{GHS}
	D. Garfinkle, G. Horowitz and A. Strominger,
	Phys. Rev. D \textbf{43} (1991) 3140;
	Erratum, Phys. Rev. D \textbf{45} (1992) 3888.
	
	\bibitem{KLOPP}
	R. Kallosh \emph{et al.},
	Phys. Rev. D \textbf{46} (1992) 5278.
	
	\bibitem{ChHsuL}
	G.-J. Cheng, R. R. Hsu and W.-F. Lin,
	J. Math. Phys. \textbf{35} (1994) 4839.
	
	\bibitem{GKLTT}
	G. W. Gibbons \emph{et al.},
	Nucl. Phys. B \textbf{416} (1994) 850.
	
	\bibitem{BBFM}
	U. Bleyer \emph{et al.},
	Astron. Nachr. \textbf{315} (1994) 399.
	
	\bibitem{BI}
	U. Bleyer and V. D. Ivashchuk,
	Phys. Lett. B \textbf{332} (1994) 292.
	
	\bibitem{PTW}
	S. J. Poletti, J. Twamley and D. L. Wiltshire,
	Class. Quantum Grav. \textbf{12} (1995) 1753;
	Erratum, Class. Quantum Grav. \textbf{12} (1995) 2355.
	
	\bibitem{Br0}
	K. A. Bronnikov,
	Grav. Cosmol. \textbf{1} (1995) 67.
	
	\bibitem{LY}
	H. L\"u and W. Yang,
	Class. Quantum Grav. \textbf{30} (2013) 235021.
	
	\bibitem{IMtop}
	V. D. Ivashchuk and V. N. Melnikov,
	Class. Quantum Grav. \textbf{18} (2001) R87.
	
	\bibitem{Ifbb}
	V. D. Ivashchuk,
	J. Geom. Phys. \textbf{86} (2014) 101.
	
	\bibitem{Dav}
	E. A. Davydov,
	Theor. Math. Phys. \textbf{197} (2018) 1663.
	
	\bibitem{GalZad}
	A. Zadora, D. V. Gal'tsov and C.-M. Chen,
	Phys. Lett. B \textbf{779} (2018) 249.
	
	\bibitem{AIMT}
	M. E. Abishev \emph{et al.},
	Grav. Cosmol. \textbf{25} (2019) 374.
	
	\bibitem{IMNT}
	V. D. Ivashchuk \emph{et al.},
	Grav. Cosmol. \textbf{29} (2023) 411.
	
	\bibitem{CGP}
	M. Cveti\v{c}, G. W. Gibbons and C. N. Pope,
	Phys. Rev. D \textbf{94} (2016) 106005.
	
	\bibitem{IKMN}
	V. D. Ivashchuk \emph{et al.},
	Grav. Cosmol. \textbf{31} (2025) 591.
	
	\bibitem{CMBWZ}
	V. Cardoso \emph{et al.},
	Phys. Rev. D \textbf{79} (2009) 064016.
	
	\bibitem{KZh}
	R. A. Konoplya and A. Zhidenko,
	Rev. Mod. Phys. \textbf{83} (2011) 793.
	
	\bibitem{Vagn}
	S. Vagnozzi \emph{et al.},
	Class. Quantum Grav. \textbf{40} (2023) 165007.
	
	\bibitem{PTs}
	V. Perlick and O. Yu. Tsupko,
	Phys. Rep. \textbf{947} (2022) 1.
	
	\bibitem{BTIMNU}
	K. Boshkayev \emph{et al.},
	Phys. Dark Univ. \textbf{48} (2025) 101862.
	
	\bibitem{IBBKMNZ}
	V. D. Ivashchuk \emph{et al.},
	Grav. Cosmol. \textbf{31}(3) (2025) 392.
	
	\bibitem{Vert}
	V. Vertogradov and A. \"Ovg\"un,
	Phys. Lett. B \textbf{854} (2024) 138758.
	
	\bibitem{KSt}
	R. A. Konoplya and Z. Stuchlik,
	Phys. Lett. B \textbf{771} (2017) 597.
	
	\bibitem{1984PhLA..100..231B}
	H. J. Blome and B. Mashhoon,
	Phys. Lett. A \textbf{100} (1984) 231.
	
	\bibitem{1996PhRvD..54.7470A}
	N. Andersson and H. Onozawa,
	Phys. Rev. D \textbf{54} (1996) 7470.

	\end{thebibliography}
\end{document}